\documentclass[preprint,12pt]{elsarticle}

\pdfoutput=1

\usepackage[T1]{fontenc}
\usepackage{lmodern}
\usepackage{amssymb,amsmath}
\usepackage{graphicx}
\usepackage{booktabs}
\usepackage{subcaption}
\usepackage{xcolor}
\usepackage{listings}
\usepackage{microtype}
\usepackage[hidelinks]{hyperref}
\allowdisplaybreaks
\newcommand{\Ups}{\Upsilon}
\newcommand{\CU}{C_{\Ups}}
\newcommand{\dphi}{\delta\phi}
\newcommand{\drho}{\delta\rho_r}
\newcommand{\Mp}{M_{\rm Pl}}
\newcommand{\PR}{P_{\mathcal R}}
\newcommand{\code}[1]{\texttt{#1}}
\biboptions{numbers,sort&compress}

\newcounter{bla}

\makeatletter 
\let\elsps@pprintTitle\ps@pprintTitle
\def\ps@pprintTitle{\elsps@pprintTitle\let\els@footer\@oddfoot\def\@oddfoot{\els@footer\unskip}\let\@evenfoot\@oddfoot}
\makeatother

\begin{document}
\begin{frontmatter}

\title{WI2easy 2.0: Mathematica and Fortran programs for the primordial spectrum of warm inflation}

\author[a]{Gabriel S. Rodrigues\corref{author}}
\author[a]{Rudnei O. Ramos}
\cortext[author]{Corresponding author.\\ \textit{E-mail addresses: gabriel.desenhista.gr.gr@gmail.com (G. S. Rodrigues), rudnei@uerj.br (R. O. Ramos)} }
\address[a]{Departamento de F\'isica Te\'orica, Universidade do Estado do Rio de Janeiro, 20550-013 Rio de Janeiro, RJ, Brazil}

\begin{abstract}
In warm inflation the inflaton dissipates energy into a radiation bath while the universe expands. 
When the dissipation coefficient depends on the temperature, the inflaton and radiation perturbations are coupled, 
and the curvature spectrum has to be computed numerically for each model. 
We present the second release of \texttt{WI2easy}, which does this for any single-field potential and any dissipation 
coefficient which can be a function of temperature and/or inflaton field amplitude. 
This release has two programs that solve the same equations, offer the same options and write the same files: 
a Mathematica package, designed for ease of use, and a Fortran program with OpenMP and an optional graphical interface, 
designed for speed. For a chosen dissipation ratio at the pivot scale, one command finds the background, 
normalizes the potential to the observed amplitude on the numerical spectrum, and returns the scalar spectrum, 
its tilt and running, and the tensor-to-scalar ratio. The perturbations are described by a deterministic equation 
for their covariance matrix. We explain how to use both programs and how to add a new potential or dissipation coefficient. 
We provide examples of results obtained by each code. 
\\

\noindent \textbf{PROGRAM SUMMARY}

\begin{small}
\noindent
{\em Program Title:} \texttt{WI2easy} 2.0 \\
{\em CPC Library link to program files:} (to be added by Technical Editor) \\
{\em Developer's repository link:} https://github.com/RudneiRamos/WI2easy-2.0 \\
{\em Licensing provisions:} MIT \\
{\em Programming language:} Wolfram Language (Mathematica); Fortran 2008 with OpenMP; Python~3 for the optional graphical interface \\
{\em Supplementary material:} User manual, example models, notebook and input files, test run with expected output, validation data \\
{\em Journal reference of previous version:} G.~S. Rodrigues and R.~O. Ramos, J. Cosmol. Astropart. Phys. 09 (2025) 014 \\
{\em Does the new version supersede the previous version?:} Yes \\
{\em Reasons for the new version:} Large scans of parameters need a faster program that does not depend on commercial 
software, and the calculation required several commands and a normalization of the potential made separately from the numerical spectrum. \\
{\em Summary of revisions:} New Fortran program and graphical interface; new Mathematica package with a single command; 
potential normalized on the numerical spectrum at each dissipation ratio; spectral tilt, running and tensor-to-scalar 
ratio from integrated modes; optional determination of the number of e-folds from the reheating history. \\
{\em Nature of problem:} In warm inflation with a temperature-dependent dissipation coefficient, the inflaton and 
radiation perturbations are coupled, and the primordial spectrum must be computed numerically for each model.\\
{\em Solution method:} The background is found by shooting. The perturbations are obtained from a deterministic 
equation for their covariance matrix, and the amplitude of the potential is adjusted until the numerical spectrum 
has the observed value.\\
{\em Additional comments including restrictions and unusual features:} Canonical kinetic term, constant number 
of relativistic degrees of freedom, linear perturbations. Tested on Linux with gfortran 13.3.0 and Wolfram 14.3 
and 15.0; macOS and Windows were not tested.\\
\end{small}
\end{abstract}

\end{frontmatter}

\section{Introduction}\label{sec:intro}

Warm inflation (WI)~\cite{Berera:1995wh,Berera:1995ie} is a realization of inflation in which the inflaton $\phi$ transfers 
part of its energy to light fields during the slow-roll inflationary dynamics. If these fields thermalize fast enough, 
a radiation bath with temperature $T$ above the Hubble rate $H$ accompanies the accelerated expansion, 
and the primordial perturbations are mainly thermal, while in cold inflation (CI) they are quantum. 
Reviews of WI are given, e.g., in Refs.~\cite{Berera:2008ar,Kamali:2023lzq,Berera:2023liv}. The energy transfer in WI is 
described by a dissipation coefficient $\Ups(\phi,T)$, which can be a simultaneous function of the thermal radiation bath temperature $T$ and
inflaton amplitude $\phi$ and whose form follows from the interactions of the inflaton with other field degrees of freedom depending
on the microscopic model construction~\cite{Berera:1998gx,Berera:1998px,Bastero-Gil:2009sdq,Bastero-Gil:2010dgy,Bastero-Gil:2012akf}. 
Many examples of model constructions for WI have been given in the literature, which can lead to different dissipation 
coefficients~\cite{Bastero-Gil:2016qru,Berghaus:2019whh,Laine:2021ego,Berghaus:2025dqi,ORamos:2025uqs,Ghoshal:2026vtp,Sundrum:2026jsb,ORamos:2026cws}. 
The background and perturbation dynamics in WI depend on both the primordial inflaton potential considered and on the form of the dissipation coefficient, 
and the predictions can be tested with measurements of the cosmic microwave background 
(CMB)~\cite{Planck:2018jri,BICEP:2021xfz,AtacamaCosmologyTelescope:2025nti}.

The strength of the dissipation is measured by $Q=\Ups/3H$. If $\Ups$ does not depend on the temperature, the curvature spectrum has 
an analytic approximation~\cite{Ramos:2013nsa}. If it does, a fluctuation of the temperature changes the friction acting on the 
inflaton, and the inflaton and radiation perturbations grow together~\cite{Graham:2009bf,Bastero-Gil:2011rva,Bastero-Gil:2014jsa}. 
The spectrum is then larger than the approximation by a factor $G(Q)$, which can reach many orders of magnitude for $Q\gg1$. 
This factor has no closed form. It is often represented by a fit made for one potential and one dissipation coefficient, as in 
the comparison with observations of Ref.~\cite{Benetti:2016jhf}, but a fit cannot be used safely for a different model, 
and a new form of $\Ups$ requires a new calculation.

Recently, a few public programs have been proposed to compute the spectrum in WI numerically. 
For instance, \texttt{WarmSPy}~\cite{Montefalcone:2023pvh}, which is a Python code, works directly with the stochastic perturbation equations in WI,
averaging over many realizations of the stochastic equations to obtain the scalar curvature power spectrum. 
The first version of \texttt{WI2easy}~\cite{Rodrigues:2025neh}, a Mathematica program, solves instead a matrix deterministic equation for the two-point functions of the perturbations and based on the method devised in Refs.~\cite{Ballesteros:2022hjk,Ballesteros:2023dno}. \texttt{SWIM}~\cite{Kumar:2026mvz} 
is a C++ and Python program with an interface to parameter estimation codes, and its module \texttt{DSWIM}~\cite{Kumar:2026eak} also uses the 
deterministic method. \texttt{Warm-Inflation}~\cite{Rogelj:2026kgr} is a Mathematica program based on gauge-invariant equations and it 
also follows the perturbations during reheating.

This paper presents the second release of \texttt{WI2easy}. It replaces the original code by two programs that solve the same equations, 
have the same options and write the same output files:
\begin{itemize}
\item a \emph{Mathematica package}, designed for ease of use. A model is a short list of formulas, one command does the whole calculation, 
and the results can be plotted and manipulated in a simple notebook;
\item a \emph{Fortran program}, designed for speed and to work with large scans. 
It needs only free software, takes less than a second for typical points, and is suited to sweeps over many parameters. 
A graphical interface, which runs in a web browser, can be used instead of the command line.
\end{itemize}
The new elements in the new two versions of the code with respect to version 1.0 are the automated self-consistent normalization of 
the primordial inflaton potential on the numerical spectrum at each value of the dissipation ratio. The observational quantities, which include 
the spectral index, its running and the tensor-to-scalar ratio are all obtained from integrated modes directly from the perturbation numerical spectrum. 
It does not rely on any semi-analytical formula for the power spectrum and also it does not need the function $G(Q)$, as in previous codes, to obtain 
the relevant cosmological observables, since it works directly with the numerical solution of the complete perturbation equations in WI. 
For statistical analyses of cosmological data, \texttt{SWIM} already has an interface that the original version of \texttt{WI2easy} did 
not provide, but in this release, the data for the power spectrum as a function of the modes is readily available and can be used as input in
statistical codes like \texttt{CAMB}~\cite{Lewis:1999bs} and \texttt{COSMOMC}~\cite{Lewis:2002ah,Lewis:2013hha}.

In both programs in this release, the user gives the potential, the dissipation coefficient, the value $Q_*$ of the dissipation ratio at the pivot 
scale and the number of e-folds $N_e$ of inflation after it. The program returns the amplitude of the potential and the constant in $\Ups$ that 
reproduce the observed amplitude of the spectrum, together with the spectral index $n_s$, its running $\alpha_s$, the tensor-to-scalar ratio $r$
and, for comparison purposes with previous results, also $G(Q_*)$.

This paper is organized as follows. In Sec.~\ref{sec:wi}, we review WI and the equations that are solved. In Sec.~\ref{sec:codes}, we describe 
what the programs do, while in Sec.~\ref{sec:usage}, we show how to use each of them. In Sec.~\ref{sec:newmodel}, we explain how to add a new model. 
In Sec.~\ref{sec:examples}, we give examples of results that can be obtained with the codes. In Sec.~\ref{sec:validation}, we give performance results when
using the codes. We conclude in Sec.~\ref{sec:conclusions}. The appendices contain the technical details, including the matrices of the perturbation equations, 
the numerical procedure, some corrections to the equations printed in Ref.~\cite{Rodrigues:2025neh}, and the list of output columns.

\section{WI in brief}\label{sec:wi}

We use natural units and set the reduced Planck mass $\Mp=m_{\rm Pl}/\sqrt{8\pi}$ to 1, where $m_{\rm Pl}=1.22\times10^{19}$~GeV is the Planck mass. The scale factor is $a$, $H=\dot a/a$ is the Hubble rate and $k$ is a comoving wavenumber. A dot is a derivative with respect to cosmic time $t$ and a prime a derivative with respect to the number of e-folds $N$, with $dN=H\,dt$. A subscript $*$ means that a quantity is evaluated when the pivot scale $k_*$ crosses the horizon, $k_*=a_*H_*$.

\subsection{Background dynamics}\label{sec:background}

The inflaton, with potential $V(\phi)$, and the radiation, with energy density $\rho_r=\pi^2g_*T^4/30$, obey
\begin{align}
&\ddot\phi+(3H+\Ups)\,\dot\phi+V_{,\phi}=0,\label{eq:bgphi}\\
&\dot\rho_r+4H\rho_r=\Ups\,\dot\phi^2,\label{eq:bgrho}\\
&3H^2=\tfrac12\dot\phi^2+V+\rho_r,\label{eq:friedmann}
\end{align}
where $g_*$ is the constant number of relativistic degrees of freedom. We write
\begin{equation}
V=V_0\,\hat V(\phi),\qquad \Ups=\CU\,f(\phi,T),\qquad Q\equiv\frac{\Ups}{3H}.
\label{eq:model}
\end{equation}
A model is defined by the two functions $\hat V$ and $f$. The constants $V_0$ and $\CU$ are results of the calculation: 
they follow from the observed amplitude of the spectrum and from the chosen $Q_*$. They are automatically computed by the codes.
The local dependence of $\Ups$ on $T$ and $\phi$ is described by
\begin{equation}
c\equiv\frac{\partial\ln\Ups}{\partial\ln T},\qquad p\equiv\frac{\partial\ln\Ups}{\partial\ln\phi},
\label{eq:cp}
\end{equation}
which are constant for $\Ups\propto T^c\phi^p$ but functions of $\phi$ and $T$ in general. Inflation ends when
\begin{equation}
\epsilon_H\equiv-\frac{\dot H}{H^2}=\frac{\dot\phi^2+\tfrac43\rho_r}{2H^2}
\label{eq:epsH}
\end{equation}
reaches 1 or, in hybrid models, when $\phi$ reaches a critical value given by the user. The conditions for a graceful exit from WI are studied in Ref.~\cite{Das:2020lut}.

\subsection{Perturbations}\label{sec:perturbations}

The perturbed variables are the inflaton $\dphi$, the radiation energy density $\drho$ and the radiation momentum $\Psi_r$. We work in the uniform-curvature gauge, with metric perturbations $\alpha$ and $\kappa$, following Refs.~\cite{Hwang:1991aj,Hwang:2001fb,Rodrigues:2025neh}. In Fourier space,
\begin{align}
&\delta\ddot\phi+(3H+\Ups)\,\delta\dot\phi+\left(\frac{k^2}{a^2}+V_{,\phi\phi}\right)\dphi+\dot\phi\,\delta\Ups
\nonumber\\&\qquad
-\dot\phi\,(\kappa+\dot\alpha)-\left[2\ddot\phi+(3H+\Ups)\dot\phi\right]\alpha
=\sqrt{\mathcal D}\,\xi+\xi_q,
\label{eq:dphi}\\
&\delta\dot\rho_r+4H\,\drho-\frac{k^2}{a^2}\Psi_r-\dot\phi^2\,\delta\Ups-2\Ups\dot\phi\,\delta\dot\phi-\frac43\rho_r\,\kappa
\nonumber\\&\qquad
+\left(\Ups\dot\phi^2+4H\rho_r\right)\alpha=-\dot\phi\,\sqrt{\mathcal D}\,\xi,
\label{eq:drho}\\
&\dot\Psi_r+3H\Psi_r+\Ups\dot\phi\,\dphi+\frac13\drho+\frac43\rho_r\,\alpha=0,
\label{eq:psi}
\end{align}
where the metric perturbations are fixed by the constraints
\begin{equation}
H\alpha=\tfrac12\left(\dot\phi\,\dphi-\Psi_r\right),\qquad
H\kappa=-\tfrac12\left(\dot\phi\,\delta\dot\phi-\dot\phi^2\alpha+V_{,\phi}\,\dphi+\drho\right),
\label{eq:constraints}
\end{equation}
and the perturbation of the dissipation coefficient is
\begin{equation}
\delta\Ups=\Ups\left(\frac{c}{4}\,\frac{\drho}{\rho_r}+p\,\frac{\dphi}{\phi}\right).
\label{eq:dUps}
\end{equation}
The term with $c$ couples the inflaton to the radiation and is the origin of the growth of the spectrum. 

The noise $\xi$ is Gaussian, with $\langle\xi(\mathbf k,t)\,\xi(\mathbf k',t')\rangle=a^{-3}(2\pi)^3\delta(\mathbf k+\mathbf k')\,\delta(t-t')$ 
and $\mathcal D$ is the strength of the dissipative noise, which follows from the fluctuation--dissipation theorem~\cite{Gleiser:1993ea,Berera:2008ar}. 
For a mode of physical frequency $\omega=k/a$,
\begin{equation}
\mathcal D=\Ups\,\omega\coth\left(\frac{\omega}{2T}\right)=\Ups\,\omega\left[1+2n_{\rm B}(\omega)\right],\qquad
n_{\rm B}(\omega)=\frac{1}{e^{\omega/T}-1}.
\label{eq:noise}
\end{equation}
The term with $n_{\rm B}$ describes the thermal fluctuations of the radiation bath and tends to the classical value $2\Ups T$ when $\omega\ll T$.\footnote{In version 1.0 of \texttt{WI2easy}~\cite{Rodrigues:2025neh}, the classical amplitude $\mathcal D=2\Ups T$ was simply assumed for all modes.}
The zero-point part, $\Ups\omega$, does not generate the vacuum spectrum of CI, which corresponds to 
a variance $H^2/(4\pi^2)$ of $\dphi$ per logarithmic interval of $k$. It only replaces the part of the vacuum fluctuations that the 
friction removes. The CI spectrum itself comes from the quantum fluctuations of the inflaton, as described below. 
Note that the same $\xi$ appears in Eq.~(\ref{eq:drho}), multiplied by $-\dot\phi$, because the energy that the noise gives to 
the inflaton is taken from the radiation (see, e.g., Ref.~\cite{Bastero-Gil:2014jsa} where this was
first described). The two noise terms are therefore correlated. The codes give the option to switch off the term $-\dot\phi\sqrt{\mathcal D}\,\xi$, 
since many results in the literature do not include it.

The second noise, $\xi_q$, which appears in Eq.~(\ref{eq:dphi}), describes the quantum and thermal 
fluctuations of the inflaton itself~\cite{Ramos:2013nsa}. 
Whether the inflaton particles are in equilibrium with the radiation depends on interactions that are not specified by $V$ and $\Ups$, 
so this is an option of the programs:
\begin{itemize}
\item \emph{Thermal inflaton.} The occupation number is $n=(e^{H/T}-1)^{-1}$. Each mode starts from zero and is generated by a noise 
$\xi_q$, independent of $\xi$, of amplitude $H\left[(9+12\pi Q)^{1/2}(1+2n)/\pi\right]^{1/2}$~\cite{Ramos:2013nsa}. 
The vacuum part of the spectrum, which is the CI result when $Q\to0$, is then generated by $\xi_q$, and the factor $(9+12\pi Q)^{1/2}$ 
already compensates the effect of the friction on it. The zero-point part of Eq.~(\ref{eq:noise}) is therefore not included, and
\begin{equation}
\mathcal D=2\Ups\,\omega\,n_{\rm B}(\omega).
\label{eq:noisethermal}
\end{equation}
The factor $1+2n$ of $\xi_q$ and this term have different origins, and both are included: the first describes the state of the inflaton perturbations, 
which evolve in an excited state instead of the Bunch--Davies vacuum, and the second is the fluctuation--dissipation relation of the bath, proportional to $\Ups$. 
This option therefore assumes that some interaction not included in $\Ups$ keeps the inflaton in equilibrium until horizon crossing; when the inflaton couples 
to the bath only through the interaction that gives $\Ups$, the noise of Eq.~(\ref{eq:noise}) already populates the modes, and the non-thermal option should be used.
\item \emph{Non-thermal inflaton.} In this case $n=0$ and $\xi_q=0$, and each mode starts in the Bunch--Davies vacuum, which gives the CI spectrum when $Q\to0$. 
Inside the horizon the friction reduces this part, approximately to a fraction $e^{-3QN}$ after $N$ e-folds, and the zero-point part 
$\Ups\omega$ of Eq.~(\ref{eq:noise}) replaces what is lost. With $\mathcal D=2\Ups T$ the loss is not compensated and the 
spectrum depends on the time at which the modes start. We therefore use the complete Eq.~(\ref{eq:noise}) with this option.
\end{itemize}
In both cases the classical value $\mathcal D=2\Ups T$ is available as an option, which allows comparisons with version 1.0 and with \texttt{DSWIM}.

\subsection{Covariance matrix and spectrum}\label{sec:covariance}

Only the variance of the perturbations is needed, so the stochastic equations do not have to be solved for many realizations 
of the noise~\cite{Ballesteros:2022hjk,Ballesteros:2023dno}. Let $\Phi=(\dphi,\dphi',\drho,\Psi_r)^{\mathsf T}$. 
With the number of e-folds $N$ taken as the time variable, then Eqs.~(\ref{eq:dphi})--(\ref{eq:constraints}) become 
$\Phi'+A\,\Phi=B\,(\xi_N,\xi_{q,N})^{\mathsf T}$, where $A$ is a $4\times4$ matrix, $B$ is a $4\times2$ matrix, and 
both depend on $N$ and $k$. They are given in Eqs.~(\ref{eq:Amatrix}) and (\ref{eq:Bmatrix}). The covariance matrix 
$J=\langle\Phi\Phi^{\mathsf T}\rangle$ then obeys the deterministic equation
\begin{equation}
J'=-A\,J-J\,A^{\mathsf T}+B\,B^{\mathsf T},
\label{eq:J}
\end{equation}
which gives a set of ten coupled linear equations. The curvature perturbation is defined as
\begin{equation}
\mathcal R=\frac{H}{\dot\phi^2+\tfrac43\rho_r}(\dot\phi\,\dphi-\Psi_r),
\end{equation} 
and its spectrum
\begin{equation}
\PR(k)=\frac{k^3}{2\pi^2}\,\frac{H^2}{(\dot\phi^2+\tfrac43\rho_r)^2}\left(\dot\phi^2J_{11}-2\dot\phi\,J_{14}+J_{44}\right)
\label{eq:PR}
\end{equation}
is read when it has become constant outside the horizon.

To compare models, it is useful to divide by the approximation for constant $\Ups$~\cite{Ramos:2013nsa}, which defines the growth factor $G$,
\begin{equation}
\PR(k_*)=P_{\rm SR}\;G(Q_*),\qquad
P_{\rm SR}=\left(\frac{H_*^2}{2\pi\dot\phi_*}\right)^2\left(1+2n_*+\frac{2\sqrt3\,\pi Q_*}{\sqrt{3+4\pi Q_*}}\,\frac{T_*}{H_*}\right).
\label{eq:PSR}
\end{equation}
Here $n_*$ is the value of $n$ at horizon crossing for a thermal inflaton, and $n_*=0$ otherwise. 
The function $G(Q_*)$ is an output of the programs. Contrary to the implementation done in the first release of \texttt{WI2easy},
here the results for $G(Q_*)$ are only provided for convenience and to compare with previous results. 
It is not used in the calculation of any other quantity: the amplitude, 
$n_s$, $\alpha_s$ and $r$ are all obtained directly from the numerical spectrum~(\ref{eq:PR}) and from the tensor modes.
Our stochastic perturbation equations are equivalent to the gauge-invariant ones of Refs.~\cite{Laine:2025rll,Laine:2026jec}, 
as shown in \ref{app:gaugeinv}.

\section{The two programs}\label{sec:codes}

Let us now describe what each program in this new release of \texttt{WI2easy} does.

\subsection{What a run does}\label{sec:steps}

For one value of $Q_*$ both programs carry out the same steps:
\begin{enumerate}
\item \emph{Background evolution.} For a trial $V_0$, they solve Eqs.~(\ref{eq:bgphi})--(\ref{eq:friedmann}) and find the trajectory that has $Q=Q_*$ exactly $N_e$ e-folds before the end of inflation, given by Eq.~(\ref{eq:epsH}).
\item \emph{Spectrum at the pivot mode.} They integrate Eq.~(\ref{eq:J}) for $k_*$ until $\PR$ is constant.
\item \emph{Normalization of the spectrum.} They change $V_0$ and repeat steps 1 and 2 until $\PR(k_*)$ is equal to the observed amplitude, here taken by the default
value $2.105\times10^{-9}$ at $k_*=0.05\,{\rm Mpc}^{-1}$~\cite{Planck:2018jri} (see also Ref.~\cite{Planck:2018vyg}).
\item \emph{Compute the observables.} They integrate 17 modes around the pivot. A cubic fit of $\ln\PR$ against $\ln k$ gives $n_s$ and $\alpha_s=dn_s/d\ln k$. One tensor mode gives $r$. The running in WI is discussed for example in Refs.~\cite{Das:2022ubr,Kitabayashi:2025jzh}.
\item \emph{Determine the number of e-folds} (optional). $N_e$ is not an input but is solved from the expansion history after inflation, by repeating steps 1 to 3. We call this the CMB condition. It is given by Eq.~(\ref{eq:cmb}).
\item \emph{Full spectrum at each mode} (optional). They integrate modes that cross the horizon before and after the pivot scale, and write $\PR(k)$.
\end{enumerate}
In a sweep, these steps are repeated on a list of values of $Q_*$, and each point starts from the solution of the previous one. 
The numerical methods, with the default tolerances and intervals, are described in \ref{app:numerics}. The user can change all of them.

\subsection{Types of run and output}\label{sec:modes}

In Table~\ref{tab:modes}, we list the types of run, which in Fortran are the values of \code{run\_mode} in the input file, and in Table~\ref{tab:options}, we give the 
main options with their names in the Fortran input file and in the Mathematica command. 
The complete list is in the user manual. Results are written to text files, whose names contain the model and the options, for example (one line):
\begin{lstlisting}
quartic/T3/SelfGQ_data_noCMBcond_potential=quartic_dissip=T3_Ninf=60.
           _withradnoise_withthermal_quantum-noise_coth.dat
\end{lstlisting}
Both programs use the same names and the same columns (\ref{app:output}), so a file made by one can be continued, 
compared or plotted with the tools of the other. Sweep files are updated after each value of $Q_*$, and a run can be interrupted 
without losing the points already computed.

\begin{table}[tbp]
\centering\footnotesize
\caption{Types of run.}
\label{tab:modes}
\begin{tabular}{@{}p{0.13\textwidth}p{0.41\textwidth}p{0.36\textwidth}@{}}
\toprule
Fortran & Mathematica & result \\
\midrule
\code{spectrum} & \code{"Tables" -> \{"Spectrum"\}} & $\PR(k)$ and observables for one $Q_*$ \\
\code{selfgq} & \code{"Tables" -> \{"SelfGQ"\}} & $V_0$, $\CU$, $G$, $n_s$, $\alpha_s$, $r$ and background at the pivot, for one or many $Q_*$ \\
\code{qrange} & \code{"Tables" -> \{"Qrange"\}} & same sweep in the format of \code{QrangeWI} of version 1.0; can add points where $n_s$ varies fast \\
\code{v0scan} & \code{WIr3V0Scan} & $\PR(k_*)$ against $V_0$ for fixed $Q_*$, to study models that do not converge \\
\bottomrule
\end{tabular}
\end{table}

\begin{table}[tbp]
\centering\footnotesize
\caption{Main options.}
\label{tab:options}
\setlength{\tabcolsep}{4pt}
\begin{tabular}{@{}lllp{0.27\textwidth}@{}}
\toprule
Fortran & Mathematica & default & meaning \\
\midrule
\code{thermal} & \code{"Thermal"} & 1 & thermal inflaton (1) or Bunch--Davies vacuum (0) \\
\code{radnoise} & \code{"RadNoise"} & 1 & noise in the radiation equation \\
\code{coth\_noise} & \code{"CothNoise"} & 1 & $\mathcal D$ from Eqs.~(\ref{eq:noise}) and (\ref{eq:noisethermal}) (1) or $2\Ups T$ (0) \\
\code{use\_cmb\_condition} & \code{"UseCMBcond"} & off & solve $N_e$ from the CMB condition \\
\code{pcurv} & \code{"Pcurv"} & $2.105\times10^{-9}$ & amplitude at the pivot scale \\
\code{kpivot\_mpc} & \code{"KpivotMpc"} & 0.05 & pivot scale, in Mpc$^{-1}$ \\
\code{mode\_step} & \code{"ModeStep"} & 2 & e-folds between the modes of $\PR(k)$ \\
\code{ns\_refine\_tol} & \code{"NsRefineTol"} & off & largest change of $n_s$ between two points of a \code{qrange} sweep \\
\code{v0\_rel\_tol} & \code{"V0RelTol"} & $2\times10^{-3}$ & tolerance of the normalization \\
\code{omp\_threads} & \code{"Kernels"} & 8; serial & threads or parallel kernels \\
\bottomrule
\end{tabular}
\end{table}

\subsection{Differences between the programs}

The Mathematica package takes the derivatives of $V$ and $\Ups$ symbolically and gives access to the background functions 
inside a notebook. It is the better choice to try a new model, to make plots and to study individual cases. 
The Fortran program is compiled for one model at a time and is much faster. It is the better choice for sweeps 
in $Q_*$ and for scans of the parameters of a model. The equations, the numerical defaults, the grid in $Q_*$ and 
the output are the same, so a study can begin in one program and continue in the other. The power of the code for exploring 
large parameter scans has been illustrated recently in Ref.~\cite{ORamos:2026cws}.

\subsection{Changes with respect to version 1.0}\label{sec:changes}

In Table~\ref{tab:changes}, we summarize the changes between version 1.0 of \texttt{WI2easy}~\cite{Rodrigues:2025neh} and the present version. 
The new commands replace \code{ParametersWI}, \code{FindICs}, \code{FindGQ}, \code{ObservationsWI} and \code{QrangeWI}, used in the first version and
which had to be called in sequence. The first 20 columns of the $G(Q)$ files are those of version 1.0, so programs that read the old files still work.

\begin{table}[tbp]
\centering\small
\caption{Main changes from version 1.0 to version 2.0.}
\label{tab:changes}
\begin{tabular}{@{}lll@{}}
\toprule
& version 1.0 & version 2.0 \\
\midrule
use & five commands & one command or input file \\
initial conditions & slow roll & integration from 17 e-folds earlier \\
dissipative noise & $\mathcal D=2\Ups T$ & $\mathcal D$ at $\omega=k/a$, Eqs.~(\ref{eq:noise}) and (\ref{eq:noisethermal}) \\
$V_0$ & fixed, or from $P_{\rm SR}\,G$ & numerical $\PR$, at each $Q_*$ \\
$n_s$, $\alpha_s$ & from $P_{\rm SR}\,G$ & fit to 17 integrated modes \\
$r$ & $2H_*^2/\pi^2$ & integrated tensor mode \\
CMB condition & always & optional \\
language & Mathematica & Mathematica and Fortran, parallel \\
\bottomrule
\end{tabular}
\end{table}

\section{How to use the programs}\label{sec:usage}

We now describe in detail how to use each program.

The release has two main folders, \code{mathematica/} and \code{fortran/}, and a user manual. 
A third folder, \code{test\_run/}, contains a complete test run with its input, the expected output of both programs 
and a script that compares a new output with it. In the examples below the model is $V=V_0\phi^4/4$ with $\Ups=\CU T^3$, 
which is distributed in the file \code{quartic\_T3} of both programs.

\subsection{The Mathematica program}\label{sec:mathematica}

The package is a single file and needs no installation. In a notebook opened in the folder \code{mathematica/},
\begin{lstlisting}
SetDirectory[NotebookDirectory[]];
Get["WI2easy.wl"];
model = WIr3LoadModel["models/quartic_T3.wl"];
res = WIr3Run[model, 0.1, 60.];
res["ns"]
\end{lstlisting}
computes one point with $Q_*=0.1$ and $N_e=60$. The result is an association with the entries \code{"V0"}, \code{"CUpsilon"}, 
\code{"GQ"}, \code{"ns"}, \code{"dns"} and \code{"r"}, among others, and with the names of the files that were written. 
Options are given as an association in the last argument:
\begin{lstlisting}
WIr3Run[model, 0.1, 60., <|"Tables"->{"Spectrum"}, "Parallel"->True|>]
WIr3Run[model, 1., 60., <|"Thermal"->0, "RadNoise"->0|>]
WIr3Run[model, {0.001, 10.}, 60.]
WIr3V0Scan[model, 1., 60., {1.*^-17, 1.*^-13, 9}]
\end{lstlisting}
The first line writes $\PR(k)$, using parallel kernels. The second repeats a point for a non-thermal inflaton without 
radiation noise. The third is a sweep in $Q_*$, and the fourth evaluates $\PR(k_*)$ for nine values of $V_0$. 
With the option \code{"FullRecord" -> True}, the background evolution is available as functions of $N-N_*$:
\begin{lstlisting}
res = WIr3Run[model, 0.1, 60., <|"FullRecord" -> True|>];
d = WIr3Dynamics[res];
LogPlot[{d["Q"][n], d["TH"][n], d["epsH"][n]}, {n, 0, 60}]
\end{lstlisting}
The notebook \code{WI2easy\_examples.nb} has one example of each type of run. The package can also be used from a 
terminal, with an optional number of kernels and options written as \code{name=value}:
\begin{lstlisting}
wolframscript -file wi2easy.wls models/quartic_T3.wl 0.1 60 All 8
wolframscript -file wi2easy.wls models/quartic_T3.wl 1e-3 10 60 \
              SelfGQ 8 Thermal=0
\end{lstlisting}

\subsection{The Fortran program}\label{sec:fortran}

The Fortran program needs a Fortran 2008 compiler with OpenMP, such as gfortran, and \code{make}. 
In the folder \code{fortran/},
\begin{lstlisting}
make MODEL=models/quartic_T3.f90
./wi2easy namelists/quartic_T3_spectrum.nml
\end{lstlisting}
The first command builds the executable for one model, and the second runs it with an input file. An input file is a 
Fortran namelist that contains only the values that differ from the defaults, for instance
\begin{lstlisting}
&wi
  run_mode = 'selfgq'
  q_lo = 1e-3, q_hi = 10.0
  ne = 60.0
  thermal = 1, radnoise = 1
/
\end{lstlisting}
for the same sweep as above. To compute a single point, \code{q\_lo} and \code{q\_hi} are given the same value. 
For the full spectrum at one $Q_*$, the lines with \code{run\_mode}, \code{q\_lo} and \code{q\_hi} are replaced by 
\code{run\_mode = 'spectrum'} and \code{qstar = 0.1}. The threads are used for the different wavenumbers of one point, 
while the values of $Q_*$ of a sweep are computed in order. Independent sweeps can be run at the same time as separate 
processes in separate folders.

\subsection{Graphical interface of the Fortran program}\label{sec:gui}

\begin{figure}[tbp]
\centering
\begin{subfigure}{0.66\textwidth}
\centering
\includegraphics[width=\linewidth]{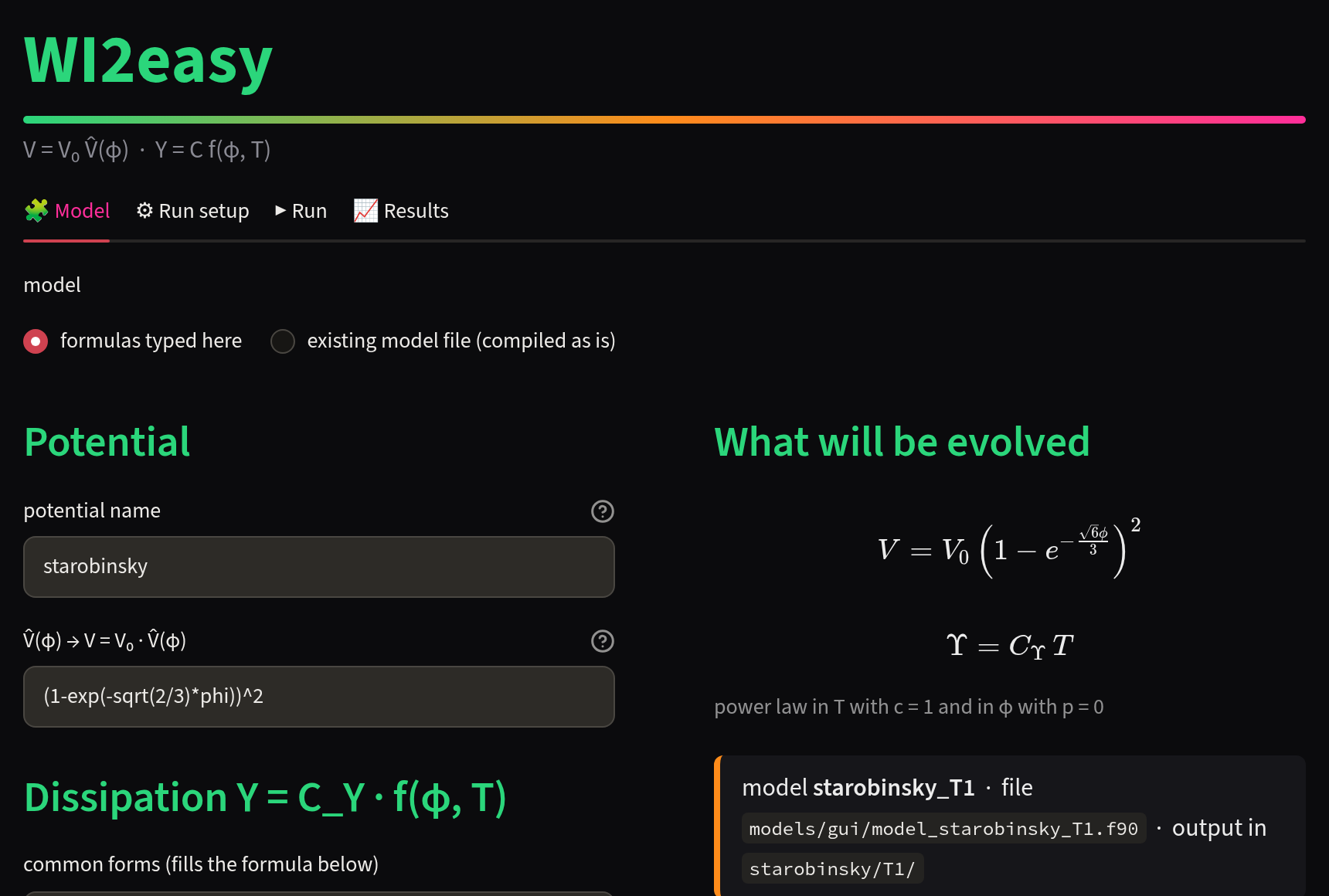}
\caption{}\label{fig:launchera}
\end{subfigure}

\begin{subfigure}{0.66\textwidth}
\centering
\includegraphics[width=\linewidth]{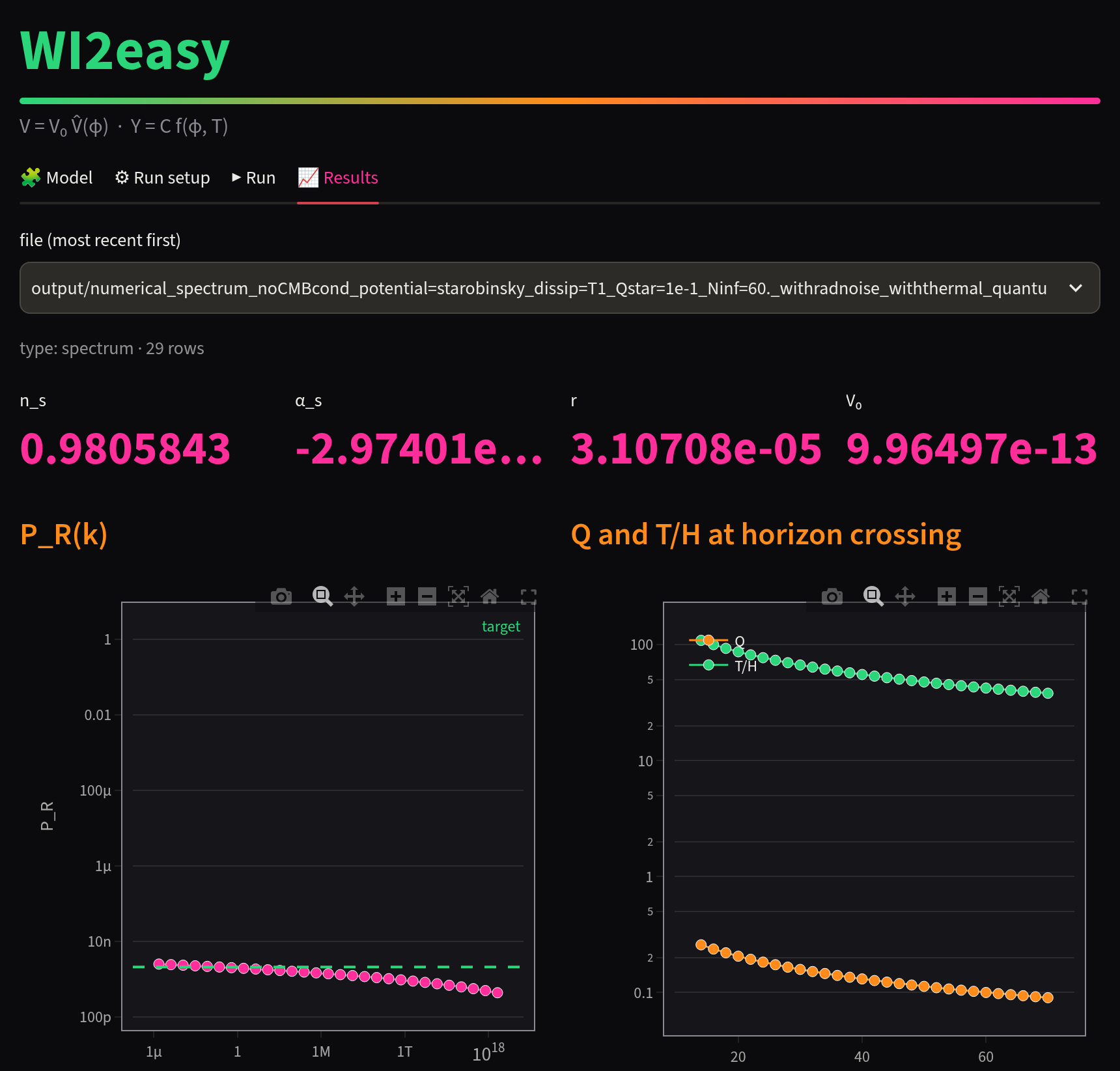}
\caption{}\label{fig:launcherb}
\end{subfigure}
\caption{Graphical interface of the Fortran program: (a) definition of a model; (b) results of a run.}
\label{fig:launcher}
\end{figure}

The command
\begin{lstlisting}
python3 wi2easy.py
\end{lstlisting}
opens the interface shown in Fig.~\ref{fig:launcher} in a web browser. On the first start it installs the Python packages 
it needs in a private environment. The interface runs locally and cannot be reached from other computers. 
The user types $\hat V(\phi)$ and $f(\phi,T)$, chooses the type of run and its options, and presses \emph{Compile} and \emph{Run}. 
In Fig.~\ref{fig:launcher}(a), we show the definition of a model with a Starobinsky potential~\cite{Starobinsky:1980te} and $\Ups\propto T$ as illustration. 
In Fig.~\ref{fig:launcher}(b), we show the results of a run of type \code{spectrum}. The results are plotted when the run ends. 
The interface writes the same model and input files that are used in the terminal and runs the same executable, 
so the two ways of working give identical results.

\section{How to add a new model}\label{sec:newmodel}

A model consists of the functions $\hat V(\phi)$ and $f(\phi,T)$ of Eq.~(\ref{eq:model}), a few flags and starting values. 
The release contains 15 examples: the 12 models studied with version 1.0, which combine quartic, fibre~\cite{Cicoli:2008gp,Chakraborty:2025yms}, 
axion-like~\cite{Freese:1990rb}, hilltop~\cite{Boubekeur:2005zm} and hybrid~\cite{Linde:1993cn} potentials, 
with $\Ups\propto T$, $T^3$ and $T^3/\phi^2$, and three new ones that are used below. 
The easiest way to add a model is to copy the example that is closest to it. As an illustration we use
\begin{equation}
\Ups=\CU\,\frac{T^3}{\mu^2+T^2},
\label{eq:T3toT}
\end{equation}
which behaves as $T^3$ for $T\ll\mu$ and as $T$ for $T\gg\mu$. It is not meant as a specific microscopic model and it is considered here only for 
illustration. However, it is a useful example, since it cannot be written as a power of $T$, and no fit of $G(Q)$ exists for it.

\subsection{In Mathematica}\label{sec:newmath}

A model is a file with a few assignments, in which $\phi$ is called \code{x}:
\begin{lstlisting}
Begin["WI2easy`Private`"];
mu        = 5.*^-5;
potential = V0*x^4/4;             (* V(phi) *)
funcdiss  = T^3/(mu^2 + T^2);     (* f(phi,T) *)
pottype   = "quartic";  disstype = "T3toT";  (* names for the files *)
V0init    = 1.*^-14;    x0i      = 22.;      (* first guesses *)
max       = 0;          hybrid   = 0;  xc = 1.;
thermal   = 1;          radnoise = 1;   gstar0 = 100.;
Ns        = 60.;        epsend   = 1.;
End[];
\end{lstlisting}
The flag \code{max} is 0 if the field rolls towards smaller values and 1 if it rolls towards larger values, 
as in hilltop potentials. With \code{hybrid = 1}, inflation ends when the field reaches \code{xc}. The variables in the 
last lines are the defaults of the options in Table~\ref{tab:options}. No derivative has to be supplied. 
The file is loaded with \code{WIr3LoadModel}, and all the commands of Sec.~\ref{sec:mathematica} can be used. 
A different potential only requires changing \code{potential}, its name and the first guesses.

\subsection{In Fortran}\label{sec:newfortran}

With the graphical interface it is enough to type the formulas. The interface computes the derivatives with 
SymPy~\cite{Meurer:2017yhf}, and writes both the Fortran file and the Mathematica file of the model.

To write a model by hand, one copies a file of the folder \code{models/} and edits the functions of the module 
\code{wi\_user\_model} listed in Table~\ref{tab:interface}. The potential functions have the arguments \code{(phi, v0, cfg)}, 
and the dissipation functions \code{(phi, temp, v0, cfg)}. For the dissipation coefficient~(\ref{eq:T3toT}), starting from 
\code{quartic\_T3.f90}, the default values become
\begin{lstlisting}
cfg%model_name       = 'my_model'
cfg%dissipation_type = 'T3toT'
cfg%model_real(1)    = 5.0e-5_dp      ! mu
\end{lstlisting}
and the results of the functions for $f$ and $\partial f/\partial T$
\begin{lstlisting}
res = temp**3/(cfg%model_real(1)**2 + temp**2)
res = temp**2*(3*cfg%model_real(1)**2 + temp**2)  &
      /(cfg%model_real(1)**2 + temp**2)**2
\end{lstlisting}
Up to 32 parameters can be stored in \code{cfg\%model\_real} and set in the input file, so they can be varied without 
compiling again. The complete example is \code{models/quartic\_T3toT\_by\_hand.f90}. Before a new model is used, 
the command
\begin{lstlisting}
make MODEL=models/my_model.f90 check
\end{lstlisting}
compares the derivatives typed by the user with finite differences. An error in a derivative does not stop a run, 
but it gives wrong results, so this test should never be skipped.

\begin{table}[tbp]
\centering\small
\caption{Procedures that a Fortran model must contain.}
\label{tab:interface}
\footnotesize
\begin{tabular}{@{}p{0.49\textwidth}p{0.45\textwidth}@{}}
\toprule
procedure & purpose \\
\midrule
\code{set\_user\_model\_defaults(cfg)} & names, flags, first guesses, default options \\
\code{initialize\_user\_model(cfg, ok)} & checks parameters; sets \code{ok = .false.} to refuse the run \\
\code{user\_potential} & $V=V_0\hat V$ \\
\code{user\_dpotential}, \code{user\_ddpotential} & $V_{,\phi}$, $V_{,\phi\phi}$ \\
\code{user\_dissipation\_shape} & $f(\phi,T)$ \\
\code{user\_dissipation\_dtemp}, \code{user\_dissipation\_dphi} & $\partial f/\partial T$, $\partial f/\partial\phi$ \\
\code{write\_user\_model\_metadata(unit, cfg)} & comment lines for the output files \\
\bottomrule
\end{tabular}
\end{table}

\subsection{If a new model does not converge}

Most failures come from first guesses that are too far from the solution. A scan in $V_0$ (\code{v0scan} or \code{WIr3V0Scan}) 
shows whether $\PR(k_*)$ reaches the observed amplitude, and at which $V_0$. That value and the corresponding $\phi_*$ are then 
used as first guesses. For $Q_*\gg1$ it is better to reach the desired value by a sweep that starts at a smaller $Q_*$. 
A model may also have no solution: in the hybrid example the constant term of the potential dominates for large $Q_*$ 
before the spectrum reaches the observed amplitude.

\section{Examples}\label{sec:examples}

In all the examples below we consider $g_*=100$ and the radiation noise is included. The inflaton is thermal, 
except where stated otherwise.\footnote{Note that here we are assuming that some interaction not included in $\Ups$ keeps the inflaton in equilibrium 
until horizon crossing (see Sec.~\ref{sec:perturbations}).}

\subsection{Background and spectrum for one value of \texorpdfstring{$Q_*$}{Q*}}
\label{sec:exone}

\begin{figure}[tbp]
\centering
\begin{subfigure}{0.485\textwidth}
\centering
\includegraphics[width=\linewidth]{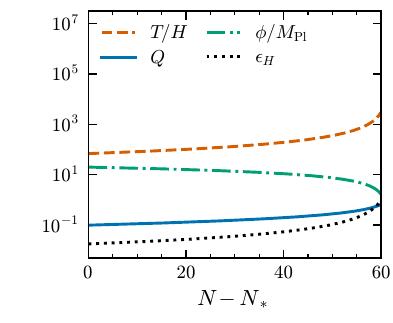}
\caption{}\label{fig:backgrounda}
\end{subfigure}\hfill
\begin{subfigure}{0.485\textwidth}
\centering
\includegraphics[width=\linewidth]{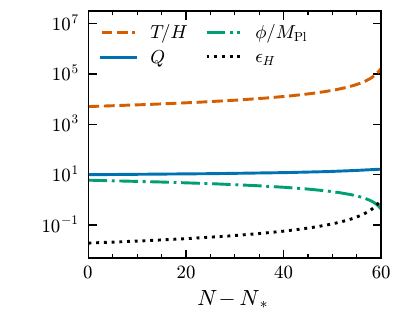}
\caption{}\label{fig:backgroundb}
\end{subfigure}
\caption{Background evolution for the quartic potential with $\Ups\propto T^3$, for (a) $Q_*=0.1$ and (b) $Q_*=10$.}
\label{fig:background}
\end{figure}

\begin{figure}[tbp]
\centering
\begin{subfigure}{0.485\textwidth}
\centering
\includegraphics[width=\linewidth]{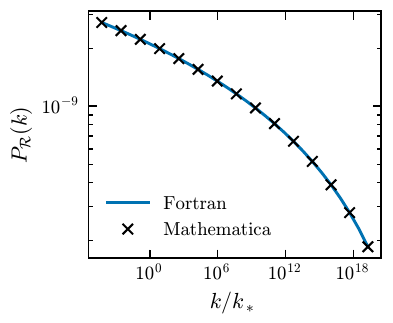}
\caption{}\label{fig:spectruma}
\end{subfigure}\hfill
\begin{subfigure}{0.485\textwidth}
\centering
\includegraphics[width=\linewidth]{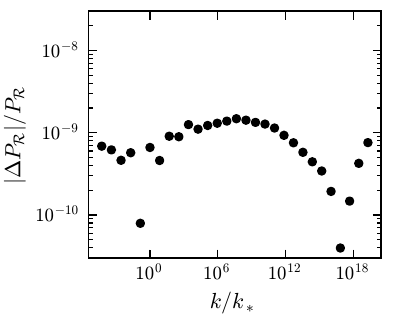}
\caption{}\label{fig:spectrumb}
\end{subfigure}
\caption{Quartic potential with $\Ups\propto T^3$ and $Q_*=0.1$: (a) curvature spectrum; (b) relative difference between the two programs.}
\label{fig:spectrum}
\end{figure}

For the quartic potential with $\Ups=\CU T^3$, $Q_*=0.1$ and $N_e=60$, the commands of Sec.~\ref{sec:usage} give
\begin{gather*}
V_0=2.508\times10^{-16},\qquad \CU=2.75\times10^{5},\qquad G=4.660,\\
n_s=0.97174,\qquad \alpha_s=-5.09\times10^{-4},\qquad r=3.21\times10^{-4}.
\end{gather*}
In Fig.~\ref{fig:background}, we show the background dynamics for this case and for $Q_*=10$, obtained with \code{WIr3Dynamics}, 
from the horizon crossing of the pivot scale to the end of inflation. The condition $T>H$ holds during the whole evolution, 
and for this model $Q$ and $T/H$ increase with time. For $Q_*=0.1$ inflation starts with weak dissipation, and $Q=0.66$ at the end. 
Stronger dissipation slows the field. Its excursion between horizon crossing and the end of inflation, $\Delta\phi$, is $18.4\,\Mp$ 
for $Q_*=0.1$ and $5.6\,\Mp$ for $Q_*=10$. In Fig.~\ref{fig:spectrum}, we show the spectrum for $Q_*=0.1$, computed with the two programs.

\subsection{Thermal and non-thermal inflaton}
\label{sec:exthermal}

The state of the inflaton matters at weak dissipation. We repeated the calculation for the same model with \code{thermal = 0}. 
The constant $V_0$ needed for the observed amplitude is larger for a non-thermal inflaton by factors of 9.7, 1.28 and 1.24 at $Q_*=10^{-3}$, 1 and 10,
respectively. 
At $Q_*=10^{-3}$, $r=0.144$ is found instead of $0.015$, while $n_s$ changes by about $0.003$ or less in the three cases. 

The effect of the noise strength is smaller. With $\mathcal D=2\Ups T$ instead of Eq.~(\ref{eq:noise}), $V_0$ for a non-thermal inflaton would be $3.9\%$ larger 
at $Q_*=10^{-3}$ and would change by less than $0.1\%$ in the other two cases. For a thermal inflaton, $2\Ups T$ instead of Eq.~(\ref{eq:noisethermal}) would increase $G$ by at most 
$3.7\%$, near $Q_*=0.02$, and by $1.2\%$ or less for $\Ups\propto T$.

\subsection{A new dissipation coefficient}\label{sec:exdiss}

\begin{figure}[tbp]
\centering
\begin{subfigure}{0.485\textwidth}
\centering
\includegraphics[width=\linewidth]{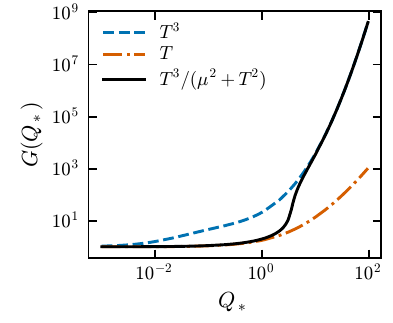}
\caption{}\label{fig:newmodela}
\end{subfigure}\hfill
\begin{subfigure}{0.485\textwidth}
\centering
\includegraphics[width=\linewidth]{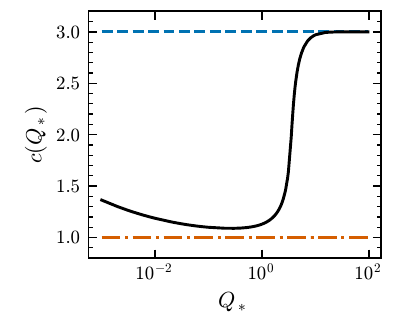}
\caption{}\label{fig:newmodelb}
\end{subfigure}

\begin{subfigure}{0.485\textwidth}
\centering
\includegraphics[width=\linewidth]{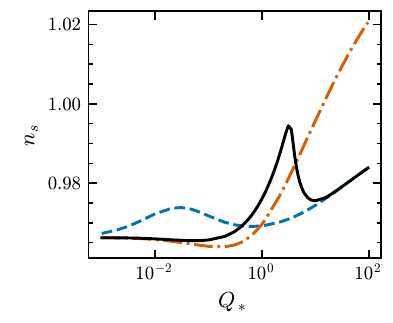}
\caption{}\label{fig:newmodelc}
\end{subfigure}
\caption{Quartic potential with three dissipation coefficients: (a) growth factor; (b) exponent $c$ at the pivot; (c) spectral index.}
\label{fig:newmodel}
\end{figure}

We now use the dissipation coefficient~(\ref{eq:T3toT}) with $\mu=5\times10^{-5}$ and the quartic potential. 
In Fig.~\ref{fig:newmodel}, we compare it (solid lines) with $\Ups\propto T$ (dash-dotted) and $\Ups\propto T^3$ (dashed). 
The temperature at the pivot decreases as $Q_*$ grows: $T_*/\mu=4.4$, $3.6$ and $0.11$ for $Q_*=0.1$, $1$ and $10$, respectively. 
The exponent 
$c$ of Eq.~(\ref{eq:cp}) at the pivot is therefore between 1.1 and 1.4 for $Q_*\lesssim2$ and close to 3 for $Q_*\gtrsim10$, 
and the growth factor $G$ of Eq.~(\ref{eq:PSR}) passes from one power law to the other. The spectral index does not 
interpolate between the two curves: it has a maximum, $n_s\simeq0.994$, near $Q_*=3$, where $c$ changes. 
This feature cannot be obtained with fits of $G(Q)$ made for constant $c$. To resolve it we used a 
\code{qrange} sweep with \code{ns\_refine\_tol = 0.002}, which adds values of $Q_*$ until $n_s$ changes by 
less than 0.002 between neighbouring points.

\subsection{A new potential}
\label{sec:expot}

\begin{figure}[tbp]
\centering
\begin{subfigure}{0.485\textwidth}
\centering
\includegraphics[width=\linewidth]{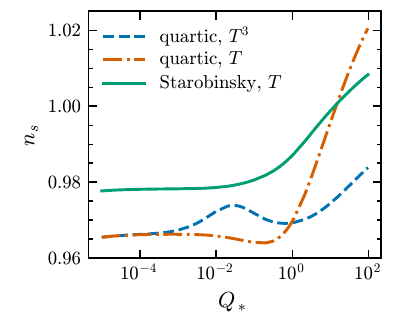}
\caption{}\label{fig:observablesa}
\end{subfigure}\hfill
\begin{subfigure}{0.485\textwidth}
\centering
\includegraphics[width=\linewidth]{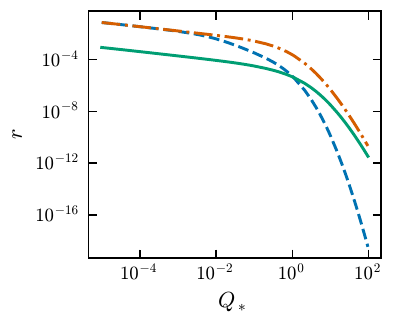}
\caption{}\label{fig:observablesb}
\end{subfigure}
\caption{(a) Spectral index and (b) tensor-to-scalar ratio for $N_e=60$.}
\label{fig:observables}
\end{figure}

The second new model has the potential of the Starobinsky model~\cite{Starobinsky:1980te} in the Einstein frame,
\begin{equation}
V=V_0\left(1-e^{-\sqrt{2/3}\,\phi}\right)^2,
\label{eq:starobinsky}
\end{equation}
which in Mathematica is
\begin{lstlisting}
potential = V0*(1 - Exp[-Sqrt[2/3]*x])^2;   x0i = 5.4;
\end{lstlisting}
In Fig.~\ref{fig:observables}, we show $n_s$ and $r$ for this potential with $\Ups\propto T$, together with the quartic potential 
with $\Ups\propto T^3$ and $\Ups\propto T$. In all cases $r$ falls quickly as the dissipation increases, because thermal fluctuations 
raise the scalar spectrum and the energy scale of inflation needed to reproduce the observed amplitude is lower. 
For the quartic potential this removes the main conflict with observations that it has in CI, as shown in Ref.~\cite{Bartrum:2013fia}: 
with $\Ups\propto T$, $r=7.3\times10^{-3}$, $2.6\times10^{-3}$ and $1.9\times10^{-4}$ at $Q_*=0.01$, $0.1$ and $1.1$, respectively,
with $n_s$ 
between $0.964$ and $0.970$. The current upper limit is $r<0.036$~\cite{BICEP:2021xfz}. For the potential~(\ref{eq:starobinsky}), 
with $\Ups\propto T$, $n_s$ grows from $0.979$ to $0.988$ in the same interval. If $\Ups\propto T^3$ is used instead, 
the spectrum of this potential is blue, with $n_s\simeq1.06$--$1.09$ for $0.01\le Q_*\le95$: $Q$ grows during inflation, 
and with it the factor $G$.

\subsection{Number of e-folds from the CMB condition}\label{sec:excmb}

The number of e-folds is related to the energy scale of inflation and to reheating~\cite{Liddle:2003as}, and in WI both 
depend on $Q_*$. With the option \code{use\_cmb\_condition = 1}, or \code{"UseCMBcond" -> True}, $N_e$ is computed 
instead of fixed. In Table~\ref{tab:cmb}, we show the effect for the quartic potential with $\Ups\propto T^3$. The number of e-folds decreases 
from 56 to 48 between $Q_*=1$ and 100, and $n_s$ decreases by 0.002 to 0.003 with respect to $N_e=60$. 
This shift is not negligible compared with the present uncertainty of $n_s$, about 0.004~\cite{Planck:2018jri}.

\begin{table}[tbp]
\centering\small
\caption{Quartic potential with $\Ups\propto T^3$: results for fixed $N_e=60$ and with $N_e$ from the CMB condition.}
\label{tab:cmb}
\begin{tabular}{@{}lccccc@{}}
\toprule
& \multicolumn{2}{c}{$N_e=60$} & \multicolumn{3}{c}{CMB condition} \\
\cmidrule(lr){2-3}\cmidrule(l){4-6}
$Q_*$ & $n_s$ & $r$ & $N_e$ & $n_s$ & $r$ \\
\midrule
1 & 0.9693 & $4.89\times10^{-6}$ & 55.8 & 0.9670 & $5.22\times10^{-6}$ \\
10 & 0.9745 & $1.21\times10^{-10}$ & 53.2 & 0.9714 & $1.34\times10^{-10}$ \\
100 & 0.9840 & $1.96\times10^{-19}$ & 48.1 & 0.9810 & $2.26\times10^{-19}$ \\
\bottomrule
\end{tabular}
\end{table}

\section{Tests and performance}\label{sec:validation}

\subsection{Comparison between the two programs}\label{sec:agreement}

The two programs were written in different languages and use different integrators, so their comparison tests both. 
For the quartic potential with $\Ups\propto T^3$ and $Q_*=0.1$, the spectra agree to better than $2\times10^{-9}$ for 
29 modes that cover 56 e-folds (see Fig.~\ref{fig:spectrum}). In a sweep of 28 values between $Q_*=0.01$ and $9.1$, 
the largest relative differences are $6\times10^{-8}$ in $G$ and $8\times10^{-8}$ in $V_0$. The convergence of the 
results with the numerical settings is shown in \ref{app:convergence}. At single points, $n_s$ agrees to about $10^{-8}$ 
and $r$ to about $5\times10^{-6}$. For the new models of Sec.~\ref{sec:examples}, for a non-thermal inflaton 
with and without radiation noise, and with the CMB condition, the differences are also below $10^{-6}$ in the amplitude 
and in $n_s$, and about $5\times10^{-6}$ in $r$.

A more demanding case is the potential $V=V_0e^{-0.2\phi^2}$ with $\Ups\propto T^3$~\cite{Das:2020xmh}, used in 
Ref.~\cite{Kumar:2026eak} to show that the calculation of version 1.0 becomes unstable near $Q_*=350$. With the settings 
of that reference, version 2.0 has no such instability: between $Q_*=310$ and 877, where $G$ grows from $8.0\times10^{12}$ to 
$5.2\times10^{16}$, the two programs agree within $2\times10^{-5}$.

\subsection{Comparison with version 1.0}
\label{sec:version1}

\begin{figure}[!htbp]
\centering
\begin{subfigure}{0.485\textwidth}
\centering
\includegraphics[width=\linewidth]{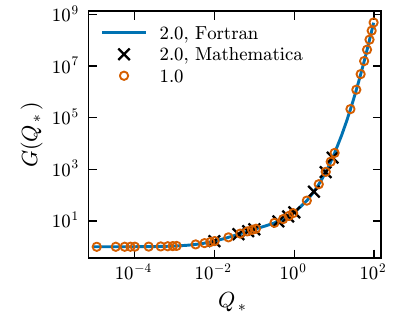}
\caption{}\label{fig:version1a}
\end{subfigure}\hfill
\begin{subfigure}{0.485\textwidth}
\centering
\includegraphics[width=\linewidth]{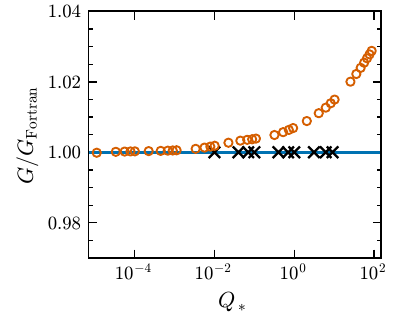}
\caption{}\label{fig:version1b}
\end{subfigure}
\caption{Quartic potential with $\Ups\propto T^3$ in versions 2.0 and 1.0: (a) growth factor; (b) ratio to the Fortran results.}
\label{fig:version1}
\end{figure}

In Fig.~\ref{fig:version1}, we compare $G(Q_*)$ with the version 1.0 of \texttt{WI2easy}~\cite{Rodrigues:2025neh}, 
for the quartic potential with $\Ups\propto T^3$, a thermal inflaton and radiation noise. Version 1.0 uses $\mathcal D=2\Ups T$, so we set \code{coth\_noise = 0} here. The two versions agree within 0.7\% for $Q_*\le1$ and 
within 3\% up to $Q_*=100$, where $G$ is close to $6\times10^8$. The default noise of Eq.~(\ref{eq:noisethermal}) lowers $G$ by at most $3.6\%$, as discussed in Sec.~\ref{sec:exthermal}. Version 1.0 uses one value of $V_0$ for the whole curve, 
while version 2.0 normalizes $V_0$ at each $Q_*$.

\subsection{Comparison with DSWIM}\label{sec:dswim}

\begin{table}[!htbp]
\centering\small
\caption{Growth factor $G$ from \texttt{DSWIM}, and relative difference of the Fortran program, $G/G_{\rm DSWIM}-1$, for the quartic potential with $\Ups\propto T^3$, $V_0=10^{-14}$ and $N_e=53$.}
\label{tab:dswim}
\begin{tabular}{@{}lcccc@{}}
\toprule
& \multicolumn{2}{c}{non-thermal} & \multicolumn{2}{c}{thermal} \\
\cmidrule(lr){2-3}\cmidrule(l){4-5}
$Q_*$ & $G_{\rm DSWIM}$ & difference & $G_{\rm DSWIM}$ & difference \\
\midrule
$1.12\times10^{-5}$ & 1.0097 & $-1.3\times10^{-3}$ & 1.0154 & $-1.3\times10^{-2}$ \\
$1.12\times10^{-3}$ & 2.5250 & $-5.8\times10^{-4}$ & 1.0942 & $-1.2\times10^{-2}$ \\
$0.108$ & 18.422 & $1.3\times10^{-5}$ & 4.9896 & $-1.5\times10^{-3}$ \\
$1.03$ & 31.517 & $3.9\times10^{-6}$ & 22.577 & $2.4\times10^{-4}$ \\
$10.2$ & $4.3841\times10^{3}$ & $1.6\times10^{-5}$ & $4.2815\times10^{3}$ & $1.4\times10^{-4}$ \\
$102$ & $6.7312\times10^{8}$ & $8.2\times10^{-9}$ & $6.7277\times10^{8}$ & $6.3\times10^{-6}$ \\
$1016$ & $3.2340\times10^{16}$ & $-4.2\times10^{-7}$ & $3.2344\times10^{16}$ & $-2.0\times10^{-7}$ \\
\bottomrule
\end{tabular}
\end{table}

\texttt{DSWIM}~\cite{Kumar:2026eak} is an independent program that uses the same deterministic method, but in the Newtonian gauge. 
It works with a fixed $V_0$ and starts the pivot mode 7 e-folds after the beginning of its 60 e-folds, so we compare it with 
our results for $N_e=53$ and the same $V_0$. The results are shown in Table~\ref{tab:dswim}. We set \code{coth\_noise = 0}, 
because \texttt{DSWIM} uses $\mathcal D=2\Ups T$. For a non-thermal inflaton the 
programs agree to $2\times10^{-5}$ or better for $0.1\lesssim Q_*\lesssim1000$, where $G$ grows by 15 orders of magnitude.
At weaker dissipation the difference is of order $10^{-3}$ or smaller.
For a thermal inflaton the difference is $1.3\%$ at $Q_*\simeq10^{-5}$ and decreases to about $2\times10^{-4}$ or less for $Q_*\gtrsim1$. 
We attribute it to the quantum noise $\xi_q$. Unlike $\xi$, it has no counterpart in the radiation equation and does not 
conserve energy, so the result can depend on the gauge at first order in the slow-roll parameters. 
We therefore do not regard this difference, even though it is small, as a numerical error.

\subsection{Run times}\label{sec:performance}

In Table~\ref{tab:times}, we give the run times on a desktop computer with an AMD Ryzen 9 3950X processor (16 cores), 
Linux Mint 22.3, gfortran 13.3.0 and Wolfram 15.0. They include the start of the program. Version 2.0 computes $V_0$, $G$, 
$n_s$, $\alpha_s$ and $r$ at every $Q_*$, while version 1.0 (GitHub, September 2026) computes $G$ for a fixed $V_0$, 
and its sweep has 72 values. The Fortran program needs 0.24~s for one point at $Q_*=0.1$, and 25~s for a sweep of 73 values of 
$Q_*$, about 22 times less than version 1.0. The Mathematica package needs about 1 minute for one point with 8 kernels. 
For $Q_*\gg1$ almost all the time is spent in the background, which is integrated in one thread, so more threads do not 
help. Several values of $Q_*$ can then be computed as separate processes.

\begin{table}[!htbp]
\centering\small
\caption{Run times in seconds for the quartic potential with $\Ups\propto T^3$.}
\label{tab:times}
\setlength{\tabcolsep}{4pt}
\footnotesize
\begin{tabular}{@{}lccccc@{}}
\toprule
& \multicolumn{2}{c}{Fortran} & \multicolumn{2}{c}{Mathematica} & version 1.0 \\
\cmidrule(lr){2-3}\cmidrule(lr){4-5}
& 1 thread & 16 threads & 1 kernel & 8 kernels & \\
\midrule
one point, $Q_*=0.1$ & 0.57 & 0.24 & 206 & 72 & --- \\
one point, $Q_*=2000$ & 22 & 21 & --- & --- & 56 \\
73 points, $10^{-5}\le Q_*\le100$ & 44 & 25 & --- & --- & 560 \\
\bottomrule
\end{tabular}
\end{table}

\subsection{Limitations and further study}\label{sec:limitations}

The programs assume a canonical kinetic term, a constant $g_*$ and a radiation fluid in equilibrium without 
viscosity~\cite{Bastero-Gil:2011rva,Bastero-Gil:2014jsa}. They take $\Ups(\phi,T)$ as given and do not test whether the radiation has time 
to thermalize, which must be verified for each microscopic model and, hence, requires a separate study that is model dependent. 
The perturbations are linear, so non-Gaussianity~\cite{Moss:2007cv,Mirbabayi:2022cbt} is not computed.

For a thermal inflaton at weak dissipation, the comparison with \texttt{DSWIM} indicates an uncertainty of about 1\% in the amplitude, 
which we attribute to the stochastic description of the inflaton and not to the numerical method. The noise $\xi$ is taken as white in time, with the strength of Eqs.~(\ref{eq:noise}) and (\ref{eq:noisethermal}) at the frequency of the mode. 
This is a good approximation when $\Ups\ll k/a$ or $k/a\ll T$. For $\Ups\propto T^3$ and weak dissipation, most of the difference between these strengths and $2\Ups T$ comes from the 
noise in the radiation equation at $k/a\gtrsim T$, where the fluid description of the radiation is itself uncertain. In the hybrid model with 
$Q_*\lesssim10^{-6}$ the field at the pivot depends exponentially on $N_e$, and $V_0$ and $r$ are determined only within a 
few per cent. We have not found this problem in the other examples.

The CMB condition assumes that the radiation produced during inflation dominates the universe afterwards and that its 
entropy is conserved. Other histories after inflation are left for further study. So is a connection to the programs 
used for the statistical analysis of CMB data~\cite{Kumar:2024hju,Santos:2024plu}, for which the speed of the 
Fortran program is useful.

\section{Conclusions}\label{sec:conclusions}

We have presented \texttt{WI2easy} 2.0, a set of two programs that compute the primordial spectrum of WI for a potential 
and a dissipation coefficient chosen by the user. The Mathematica package is convenient to explore a model, and the 
Fortran program to scan its parameters (for a recent example of application, see e.g.~\cite{ORamos:2026cws}). They solve the same 
equations and write the same files, and their results agree to better than $10^{-6}$ in the amplitude and in $n_s$. 
They also agree with the independent program \texttt{DSWIM}.

With respect to version 1.0, the calculation is made with a single command, and the normalization of the potential, 
the spectral index, its running and the tensor-to-scalar ratio are obtained directly from the numerical spectra, 
without fits of $G(Q)$. This allows the study of models for which no fit exists. The example we have considered with a dissipation 
coefficient that changes from $T^3$ to $T$ is an example of the use of this. There, the model has a feature in the spectral 
index that is absent for either power law form for the dissipation coefficient. The assumptions of the programs and the issues 
left for further study are discussed in Sec.~\ref{sec:limitations}.

\appendix

\section{Matrices of the perturbation equations}
\label{app:matrices}

With $y\equiv\dot\phi$ and $c$ and $p$ defined in Eq.~(\ref{eq:cp}), the nonzero elements of the matrix $A$ of Eq.~(\ref{eq:J}) are
\begin{align}
a_{12}&=-1,
\nonumber\\
a_{21}&=\frac{k^2}{a^2H^2}+\frac{V_{,\phi\phi}}{H^2}+\frac{p\,\Ups\,y}{\phi H^2}+\frac{3y^2}{H^2}+\frac{3Qy^2}{2H^2}
\nonumber\\&\quad
+\frac{2yV_{,\phi}}{H^3}-\frac{2y^2\rho_r}{3H^4}-\frac{y^4}{2H^4},
\nonumber\\
a_{22}&=3+3Q-\frac{2\rho_r}{3H^2}-\frac{y^2}{2H^2},\qquad
a_{23}=\frac{y}{3H^3}+\frac{c\,\Ups\,y}{4\rho_rH^2},
\nonumber\\
a_{24}&=\frac{2y\rho_r}{3H^4}+\frac{y^3}{2H^4}-\frac{3y}{H^2}-\frac{3Qy}{2H^2}-\frac{V_{,\phi}}{H^3},
\nonumber\\
a_{31}&=\frac{2y\rho_r}{H}-\frac{y^3\rho_r}{3H^3}+\frac{3Qy^3}{2H}+\frac{2\rho_rV_{,\phi}}{3H^2}-\frac{p\,\Ups\,y^2}{\phi H},
\nonumber\\
a_{32}&=\frac{2y\rho_r}{3H}-6HQy,\qquad
a_{33}=4+\frac{2\rho_r}{3H^2}-\frac{c\,\Ups\,y^2}{4\rho_rH},
\nonumber\\
a_{34}&=\frac{y^2\rho_r}{3H^3}-\frac{k^2}{a^2H}-\frac{2\rho_r}{H}-\frac{3Qy^2}{2H},
\nonumber\\
a_{41}&=3Qy+\frac{2y\rho_r}{3H^2},\qquad a_{43}=\frac{1}{3H},\qquad a_{44}=3-\frac{2\rho_r}{3H^2}.
\label{eq:Amatrix}
\end{align}
We checked symbolically that they follow from Eqs.~(\ref{eq:dphi})--(\ref{eq:dUps}), and numerically that they are equal to the coefficients used in the Fortran program. The nonzero elements of $B$ are
\begin{equation}
\begin{gathered}
B_{21}=b_\phi=\left(\frac{\mathcal D}{a^3H^3}\right)^{1/2},\qquad
B_{31}=b_r=-Hy\,b_\phi,\\
B_{22}=b_q=\left[\frac{(9+12\pi Q)^{1/2}(1+2n)}{\pi\,a^3H}\right]^{1/2},
\end{gathered}
\label{eq:Bmatrix}
\end{equation}
where the first column corresponds to $\xi$, with $\mathcal D$ as defined in Sec.~\ref{sec:perturbations}, and the second to $\xi_q$. Therefore
\begin{equation}
\begin{gathered}
(BB^{\mathsf T})_{22}=b_\phi^2+b_q^2,\qquad (BB^{\mathsf T})_{33}=b_r^2,\\
(BB^{\mathsf T})_{23}=(BB^{\mathsf T})_{32}=b_\phi b_r=-\frac{\mathcal D\,y}{a^3H^2}.
\end{gathered}
\label{eq:cross}
\end{equation}
The last element is the correlation between the noise terms of the inflaton and of the radiation. For a non-thermal inflaton $b_q=0$, and without radiation noise $b_r=0$.

The initial condition is $J=0$ for a thermal inflaton. For a non-thermal inflaton it is the Bunch--Davies vacuum,
\begin{equation}
J_{11}=-J_{12}=\frac{1}{2ka^2},\qquad J_{22}=\frac{1}{2ka^2}\left(1+\frac{k^2}{a^2H^2}\right),
\end{equation}
with the other elements equal to zero.

\section{Relation to the gauge-invariant equations}
\label{app:gaugeinv}

References~\cite{Laine:2025rll,Laine:2026jec} do not fix a gauge. They use three curvature perturbations, defined from the inflaton, the velocity of the radiation 
and its temperature. In the uniform-curvature gauge used here they are
\begin{equation}
\mathcal R_\phi=-\frac{H}{\dot\phi}\,\dphi,\qquad
\mathcal R_v=\frac{3H}{4\rho_r}\,\Psi_r,\qquad
\mathcal R_T=-\frac{H}{\dot\rho_r}\,\drho.
\label{eq:gaugeinv}
\end{equation}
We checked symbolically that, with this change of variables, Eqs.~(\ref{eq:dphi})--(\ref{eq:dUps}) give exactly Eqs.~(2.13)--(2.15) of Ref.~\cite{Laine:2025rll} 
for a constant $g_*$ and a potential that does not depend on $T$. This includes the metric perturbations and the noise term of the radiation, which has the same sign and 
the same correlation with the noise of the inflaton. The curvature perturbation $\mathcal R$ of Sec.~\ref{sec:covariance} is, up to a sign, 
the average of $\mathcal R_\phi$ and $\mathcal R_v$ with weights $\dot\phi^2$ and $\tfrac43\rho_r$. The three perturbations in Eq.~(\ref{eq:gaugeinv}) are equal outside the horizon, 
so the same noise gives the same spectrum.

The strength of the noise is different. Reference~\cite{Laine:2025rll} starts from the Bunch--Davies vacuum, as in our non-thermal option, but uses only the thermal part of the noise, 
as in Eq.~(\ref{eq:noisethermal}), with $k/a$ replaced by an effective frequency that includes the expansion and the curvature of the potential. 
The part of the vacuum fluctuations removed by the friction is then not replaced. The two choices agree when $T\gg H$ and the dissipation is strong, 
where the thermal fluctuations dominate. We have independently compared them, using both in our Fortran program, 
and we found small differences at weak dissipation, due to the different treatment of the noise. 
Reference~\cite{Laine:2026jec} uses the classical value $\mathcal D=2\Ups T$. Neither of them includes the noise $\xi_q$.

\section{Numerical procedure}\label{app:numerics}

The numbers quoted in this appendix are the default values.

\subsection{Background evolution}
In terms of number of e-folds $N$, Eqs.~(\ref{eq:bgphi}) and (\ref{eq:bgrho}) become
\begin{equation}
\phi'=\frac{y}{H},\qquad y'=-3(1+Q)\,y-\frac{V_{,\phi}}{H},\qquad \rho_r'=-4\rho_r+3Qy^2.
\end{equation}
The integration starts 17 e-folds before the horizon crossing of the pivot scale, so that the initial conditions are forgotten. The first estimate of the initial point uses the slow-roll evolution of $Q$,
\begin{equation}
\frac{dQ}{dN}=\frac{2Q\left[(2+c)\epsilon-c\,\eta-2p\,\sigma\right]}{4-c+(4+c)Q},\qquad
\epsilon=\frac12\left(\frac{V_{,\phi}}{V}\right)^2,\quad \eta=\frac{V_{,\phi\phi}}{V},\quad \sigma=\frac{V_{,\phi}}{\phi V}.
\end{equation}
The initial values of $\ln\phi$ and $\ln Q$ are then corrected by a Newton method with line search until the full solution satisfies $Q=Q_*$ at the pivot and has $N_e$ e-folds after it. The constant $\CU$ follows from $Q$.

\subsection{Integration}
The Fortran program uses the Dormand--Prince 5(4) method~\cite{Dormand:1980} with adaptive step, with relative tolerances of $2\times10^{-10}$ for the background and $2\times10^{-8}$ for the perturbations. The absolute tolerance of the background is scaled with the smaller of $V_0$ and $V(\phi)$, which is important for $Q_*\gg1$, where the energy scale is very low. The Mathematica package uses \code{NDSolve} with tolerances of the same order. A mode is integrated from 7 e-folds before horizon crossing until $\ln\PR$ changes by less than $10^{-5}$ in one e-fold, between 7 and 22 e-folds after horizon crossing. The 17 modes used for $n_s$ and $\alpha_s$ cross the horizon within $\pm2$ e-folds of the pivot scale. The full spectrum has one mode every 2 e-folds, from 10 e-folds before the pivot to 45 after it.

\subsection{Normalization of the variables}\label{app:units}
The value of $V_0$ needed for the observed amplitude changes by many orders of magnitude. For the quartic potential with $\Ups\propto T^3$ it goes from about $10^{-13}$ at weak dissipation to $10^{-37}$ at $Q_*=1000$. In units of $\Mp$ the variables are then very small, and an absolute tolerance that is suitable in one regime is not in another. In Ref.~\cite{Kumar:2026eak} the perturbations are rescaled with powers of $H$ to avoid the resulting numerical instabilities. The Mathematica package uses $V_0$ for the same purpose, since $H^2\simeq V/3$. The background is solved for $\phi$, $\dot\phi/\sqrt{V_0}$ and $\rho_r/V_0$, with $H$ in units of $\sqrt{V_0}$. The covariance matrix is written as $J_{ij}=J_0\,s_is_j\tilde J_{ij}$, with $s=(1,1,V_0,\sqrt{V_0})$ and a constant $J_0$ given by the noise and the vacuum variance at the time at which the mode starts, so that the integrated quantities $\tilde J_{ij}$ do not carry the scale of $V_0$. The Fortran program keeps the variables in units of $\Mp$ and controls the relative error of each one, with the absolute tolerance of the background scaled as described above. The two choices give the same results, as shown in Sec.~\ref{sec:agreement}. In both programs the time variable is $N$, the scale factor is $a=1$ when the mode crosses the horizon, so that $k=H$ at that time, and the results are written in units of $\Mp$.

\subsection{Normalization of the potential}
The equation $\PR(k_*;V_0)=\PR^{\rm obs}$ is solved in $\ln V_0$ to a relative tolerance of $2\times10^{-3}$ with a secant method, protected by bisection when the solution has been bracketed. In a sweep the first guesses come from the previous points. If a point fails, it is tried again from other values of $V_0$.

\subsection{Tensor modes}
Each polarization $h$ obeys $h''+(3-\epsilon_H)h'+(k/aH)^2h=0$, with Bunch--Davies initial conditions, normalized to $|h|=(2/k)^{1/2}/a$ inside the horizon. The spectrum summed over the two polarizations is $P_T=k^3|h|^2/\pi^2$, which gives $2H^2/\pi^2$ in de Sitter space. The programs also write the value of $r$ obtained with this last expression.

\subsection{CMB condition}
After inflation the evolution continues until the ratio of pressure to energy density reaches $0.33$, when the universe is dominated by radiation. If $N_{\rm re}$ is the number of e-folds from the pivot to this point and $T_{\rm re}$ the temperature there, entropy conservation gives~\cite{Liddle:2003as,Rodrigues:2025neh}
\begin{equation}
\frac{k_*}{a_0}=H_*\,e^{-N_{\rm re}}\left(\frac{43}{11\,g_*}\right)^{1/3}\frac{T_0}{T_{\rm re}},
\label{eq:cmb}
\end{equation}
where $a_0$ is the present scale factor and $T_0$ the present temperature of the CMB. The value of $N_e$ is changed until this condition is satisfied, with $V_0$ normalized at each step.

\subsection{Convergence}\label{app:convergence}

Table~\ref{tab:conv} shows how the results change when the numerical settings are changed, one at a time: the modes start 9 e-folds before horizon crossing instead of 7; the spectrum is considered constant when it changes by less than $10^{-6}$ per e-fold instead of $10^{-5}$; the relative tolerances are 20 times smaller; and the fit uses $\pm1$ or $\pm3$ e-folds instead of $\pm2$, for which the largest change is given. The most important one is the time at which the modes start, which changes $G$ by $7\times10^{-4}$ at $Q_*=10^{-3}$ and by less than $10^{-5}$ for $Q_*\ge0.1$. Using 33 modes in the fit instead of 17 changes $n_s$ by less than $10^{-7}$. With the default settings, the numerical error is below $10^{-3}$ in $G$ and close to $10^{-6}$ in $n_s$. The amplitude of the spectrum reproduces the chosen value within $0.2\%$, the tolerance of the normalization.

\begin{table}[tbp]
\centering\small
\caption{Convergence for the quartic potential with $\Ups\propto T^3$: default results (first rows) and absolute changes when one setting is changed.}
\label{tab:conv}
\begin{tabular}{@{}lcccc@{}}
\toprule
$Q_*$ & $10^{-3}$ & $0.1$ & $10$ & $2000$ \\
\midrule
$G$ & 1.0576 & 4.6604 & 3952.9 & $1.0098\times10^{19}$ \\
$n_s$ & 0.96733 & 0.97174 & 0.97447 & 0.99320 \\
\midrule
start of the modes, $\Delta G/G$ & $7\times10^{-4}$ & $1\times10^{-6}$ & $9\times10^{-8}$ & $5\times10^{-8}$ \\
end of the modes, $\Delta G/G$ & $4\times10^{-6}$ & $4\times10^{-7}$ & $8\times10^{-7}$ & $8\times10^{-7}$ \\
tolerances, $\Delta G/G$ & $9\times10^{-10}$ & $5\times10^{-11}$ & $3\times10^{-10}$ & $8\times10^{-9}$ \\
fit interval, $\Delta n_s$ & $8\times10^{-7}$ & $8\times10^{-9}$ & $5\times10^{-9}$ & $5\times10^{-9}$ \\
\bottomrule
\end{tabular}
\end{table}

\section{Corrections to the equations of version 1.0}\label{app:errata}

Some equations of Ref.~\cite{Rodrigues:2025neh} contain misprints, which did not affect the code. In the notation of that reference:
\begin{itemize}
\item Eq.~(3.1): $\Gamma(3Q_*+7/2)$ should be $\Gamma(3Q_*+5/2)$, as in Ref.~\cite{Ramos:2013nsa}.
\item Eqs.~(3.13) and (3.14): the amplitude of the dissipative noise is $(6HQT)^{1/2}$, and not $(6QT)^{1/2}$.
\item Eq.~(3.13): the coefficient of $\drho$ is $c\,\Ups\dot\phi/(4\rho_r)$. The printed form, $cH/\dot\phi$, is valid only if $\rho_r=3Q\dot\phi^2/4$.
\item Eq.~(A.4): in $a_{23}$ and $a_{33}$, $T$ should be $\Ups$. In $a_{21}$ and $a_{31}$, the terms with $p$ should be multiplied by $\Ups/\phi$. The correct elements are in Eq.~(\ref{eq:Amatrix}).
\end{itemize}

\section{Output files}\label{app:output}

The columns of the output files are given here with the names used in their headers. In all of them, \code{Ninf} is the number of e-folds from the pivot to the end of inflation, \code{Nreh} the number of e-folds to the beginning of radiation domination, \code{Dphi} the excursion $\Delta\phi$ of the field in the same interval, and \code{THstar} the ratio $T_*/H_*$. Quantities are in units of the reduced Planck mass.

The files \code{SelfGQ\_data\_...dat} have one line for each $Q_*$:
\begin{lstlisting}
Qstar Qdiss(N_*) G(Q*) V0 CUpsilon phistar dphistar rstar Ninf Nreh Dphi
THstar Hstar Tempstar c p Pnum/Pcurv phi0 dphi0 rad0 ns dns/dlnk r
r_deSitter obs_ok
\end{lstlisting}
The first 20 columns are those of version 1.0. \code{Pnum/Pcurv} is the ratio of the numerical to the observed amplitude, \code{phi0}, \code{dphi0} and \code{rad0} are the initial values, \code{r\_deSitter} is $r$ with $P_T=2H_*^2/\pi^2$, and \code{obs\_ok} is 1 if the fit of $n_s$ succeeded.

The files \code{WISpectrum\_data\_...dat} have one line for each $Q_*$, with the columns of \code{QrangeWI} followed by four new ones:
\begin{lstlisting}
Qdiss CUpsilon V0 Ninf Nreh phistar Dphi THstar Hstar Tempstar r ns
dns/dlnk c p Qstar_requested Pnum/Pcurv r_deSitter G(Q*)
\end{lstlisting}

The files \code{numerical\_spectrum\_...dat} have one line for each mode, with $k/k_*$, $k$ in Mpc$^{-1}$, $\PR(k)$, and $Q$, $T/H$ and the other background quantities at horizon crossing. The header names the 20 columns.

The files \code{v0scan\_...dat} have one line for each $V_0$, with $\PR(k_*)$, its ratio to the observed amplitude, the background at the pivot, and a flag that is 0 when no solution was found.

\section*{CRediT authorship contribution statement}
Gabriel S. Rodrigues:   Writing --- review and editing, Writing --- original draft, Methodology, Conceptualization, Software, Validation; 
Rudnei O. Ramos: Writing --- review and editing, Writing --- original draft, Supervision, Methodology, Conceptualization, Software, Validation; 

\section*{Declaration of competing interest}
The authors declare that they have no known competing financial interests or personal relationships that could have appeared to influence the
work reported in this paper.

\section*{Declaration of generative AI and AI-assisted technologies}
In preparing this manuscript, the authors used
Claude (Opus 5.6 model, Anthropic) to assist with text writing for text clarity and formatting. Claude Code (also running Opus model) was
used to help in code optimization and translation of the Mathematica program to Fortran and running tests for both codes,
 all under the authors' supervision. The results were tested against the original version of \texttt{WI2easy}
and the independent program \texttt{DSWIM}, where a comparison is possible.
The authors have thoroughly reviewed and verified all text and numerical results and
take complete responsibility for the final version.

\section*{Data availability}
The programs, the example models, and the data and scripts that reproduce the figures and tables of this paper are available at Zenodo~\cite{WI2easy:zenodo}. 
Also available at https://github.com/RudneiRamos/WI2easy-2.0 .

\section*{Acknowledgements}
G.S.R. acknowledges Funda\c{c}\~ao Carlos Chagas Filho
de Amparo \`a Pesquisa do Estado do Rio de Janeiro (FAPERJ) for a Ph.D. scholarship.
R.O.R. acknowledges partial support from Conselho
Nacional de Desenvolvimento Cient\'{\i}fico e Tecnol\'ogico (CNPq),
Grant No.~319307/2025-5, and from Funda\c{c}\~ao Carlos Chagas Filho
de Amparo \`a Pesquisa do Estado do Rio de Janeiro (FAPERJ), Grant
No. E-26/200.415/2026. The authors also thank Anthropic for a ``Claude Team plan for scientists'' discount.


\end{document}